# Task-dependent costs of eye–hand coordination after stroke: temporal variability and reaching accuracy

Todd E. Hudson, PhD[1,2,3*+], Mahya Beheshti, PhD, MD[1,4+], Raivardhan Gadde, MS[1,3], Bethany Lum, MD[1], John-Ross Rizzo, MD, MSc[1,2,3,4]

[1] Department of Rehabilitation Medicine, NYU Langone Health, New York, NY, USA
[2] Department of Neurology, NYU Langone Health, New York, NY, USA
[3] Department of Biomedical Engineering, NYU Tandon School of Engineering, New York, NY, USA
[4] Department of Mechanical and Aerospace Engineering, NYU Tandon School of Engineering, New York, NY, USA

Corresponding author:

Todd E. Hudson, PhD

hudson.te@gmail.com

+ These authors contributed equally to this work.

## Abstract

Coordinated eye and hand movements require the temporal organization of distinct but interacting sensorimotor processes. We examined how stroke alters the costs and benefits of coordinating these effectors in eight controls and ten individuals with middle cerebral artery stroke performing isolated saccades, reaches under instructed fixation, and concurrent and sequential eye–hand movements. Stroke participants completed supported or unsupported reaching configurations; configuration-matched controls were available for the supported cohort. During concurrent execution, relative timing was more variable in both stroke cohorts (median interval MAD: 108 and 92 ms versus 58 ms in controls), without a clear shift in the typical interval. Sequential execution imposed a substantial saccadic initiation cost in the supported cohort (median paired increase of 282 ms versus 12 ms in controls) and increased reaching error in all five supported participants. Unsupported participants exhibited heterogeneous spatial response profiles: two improved numerically during both sequential and instructed-fixation reaching, with one showing approximately 51% lower error in both. Across stroke participants, greater proportional error costs covaried with greater reach initiation costs (Spearman $\rho = .79$); this association was exploratory and did not establish prediction or causality. Bayesian models favored increased hand-specific and marginal timing variability, while differences in shared timing remained uncertain. Stroke thus appears to alter the temporal precision and task-dependent spatial consequences of coordinated action, motivating individualized assessment and prospective tests of preparatory interference.

Keywords: stroke; eye–hand coordination; sensorimotor integration; reaching; saccades; temporal variability; Bayesian modeling

# Introduction

Visually guided reaching requires more than the ability to move the eyes and hand individually. The nervous system must coordinate visual information acquisition with motor preparation and execution in ways that meet the demands of an action. Gaze typically leads the hand, allowing high-resolution information about a target to become available before and during reaching. The preparation of eye and arm movements can nevertheless occur in parallel, and reaction times of the two effectors can covary from trial to trial (Fisk & Goodale, 1985; Gribble et al., 2002; Dean et al., 2011). Coordinating the two movements may therefore offer a functional advantage through shared preparation and timely visual feedback, but may also impose costs associated with selecting, initiating, or withholding one effector while another is engaged.

In our earlier study of middle cerebral artery (MCA) stroke, the interval between primary saccade onset and reach onset was substantially longer during reaches with either arm than in controls (Rizzo et al., 2017). Earlier saccade initiation accounted for much of this separation. Participants also frequently made additional saccades before initiating the reach. These observations implicated the relative timing of the two effectors and left the functional consequences of that timing unresolved. Eye movements can interfere with manual control after stroke (Singh et al., 2018), yet an early gaze shift may also provide time to localize the target and prepare the reach. This distinction has implications for interventions directed at gaze–reach coordination (Rizzo et al., 2019, 2020).

We therefore manipulated the temporal structure of the task. A common go cue allowed participants to organize gaze and reach onset during concurrent execution. Separate go cues introduced a nominal 1-s interval between the instruction to look and the instruction to reach. This manipulation provided an opportunity for advance visual acquisition without prescribing the actual interval between movement onsets. Reaching under instructed fixation provided a comparison without a directed gaze shift, and isolated saccades established the latency of gaze initiation in the absence of a planned reach.

An additional question concerns the role of movement variability. Relative eye–hand timing can become less consistent without a systematic shift in its typical value. Increased variability could reflect effector-specific timing fluctuations, altered shared preparation, or different strategies for organizing movement initiation. Moreover, timing variability need not be uniformly detrimental: its relationship to spatial performance may differ across tasks or individuals. Bayesian and optimal feedback control accounts emphasize the role of state estimation, uncertainty, task goals, and control costs (Körding & Wolpert, 2004; Todorov & Jordan, 2002). A statistical decomposition of behavioral latencies can help constrain hypotheses about timing, but behavioral variability alone does not directly measure neural uncertainty or determine whether variability is compensatory.

The mechanical demands of reaching may influence the relationship between coordination and spatial accuracy. Forearm support on an air sled reduces antigravity demands but may also change the interjoint coordination strategies that are available to participants. The experimental platform was modified during data collection; a complementary cohort performed the same task logic without arm support, with other acquisition differences described below. This provides an opportunity to explore heterogeneity across configurations but does not isolate an effect of support.

We asked how stroke alters the temporal and spatial costs of introducing a second effector and of separating the eye and hand cues, using the single-effector tasks as individualized references. We distinguished the typical onset interval from its trial-to-trial variability and examined whether task-dependent timing costs and trial-level timing deviations covary with reaching error. Finally, computational models assessed the contributions of effector-specific and shared timing fluctuations during concurrent performance.

# Methods

## Participants and comparison groups

Eight controls and five participants with MCA stroke (Cohort A) performed supported reaches. Five additional participants with MCA stroke (Cohort B) performed unsupported reaches. Cohorts were defined by apparatus configuration during successive acquisition periods; participants were neither randomized to configurations nor stratified by impairment. Each participant completed all tasks within one configuration. The primary controlled comparison is Cohort A versus configuration-matched controls. Cohort B provides complementary within-participant contrasts and exploratory, unmatched comparisons.

All participants provided written informed consent prior to study participation. Inclusion criteria for participants with stroke were age greater than 18 and less than 80 years; radiologically confirmed unilateral ischemic stroke in the anterior cerebral artery (ACA) or middle cerebral artery (MCA) territory; mild to moderate hemiparesis; willingness to complete all clinical and research assessments, including MRI; and the ability to provide informed consent and Health Insurance Portability and Accountability Act (HIPAA) authorization.

Exclusion criteria included a history of traumatic brain injury; neurological, medical, or musculoskeletal comorbidities that interfered with study assessments; visual or oculomotor abnormalities, including restricted ocular range of motion, clinically significant heterophoria or tropia, gaze palsies, saccadic deficits, smooth-pursuit or vergence abnormalities, visual field defects, hemispatial neglect, or legal blindness; and significant cognitive impairment, defined as a score below 24 on the Folstein Mini-Mental State Examination.

Participant demographics and clinical characteristics are summarized in Table 1. Fugl–Meyer scores (FMS) reflect motor function of the affected upper extremity (UE).

Table 1. Participant demographics and clinical characteristics by reaching configuration.

| Characteristic | Controls (n = 8) | Cohort A (n = 5) | Cohort B (n = 5) |
| --- | --- | --- | --- |
| Affected UE FMS, median (range) | — | 60 (51–66) | 62 (45–66) |
| Affected UE FMS, individual values (sorted) | — | 51, 58, 60, 66, 66 | 45, 49, 62, 63, 66 |
| Affected UE FMS, mean (SD) | — | 60.2 (6.3) | 57.0 (9.4) |
| Age, years, median (range) | 59 (45-76) | 68 (39–77) | 65 (54–78) |
| Sex, female/male | 4/4 | 1/4 | 2/3 |
| Months since stroke, median (range) | — | 3.4 (2.1–6.5) | 5.9 (4.5–28.6) |
| Lesion hemisphere, left/right | — | 2/3 | 1/4 |
| Jebsen right hand, s, median (range) | — | 80.3 (58.8–125.9) | 96.4 (70.0–112.0) |
| King–Devick, s, median (range) | — | 75.0 (46.1–83.0); n = 3 | 86.0 (52.0–105.1); n = 5 |

Controls and Cohort A used arm support. Cohort B reached unsupported. Dashes indicate measures not reported for controls. Values are median (range), mean (SD), or counts as indicated. FMS refers to the affected upper extremity (UE).

## Experimental task and cueing

Participants began each trial from a prescribed fixation and hand position and performed horizontally directed movements toward a visual target. Three auditory cues were programmed at 0, 1, and 2 s after trial onset (Figure 1). In look and reach (L&R), the target appeared at the third cue, and participants looked and reached to it. In look only (LO), the target appeared at the third cue, and participants looked without reaching. In look then reach (LtR), the target appeared at the second cue; participants were instructed to look at it, then initiate the reach at the third cue, nominally 1 s later. In reach only (RO), the target appeared at the third cue; participants were instructed to reach while maintaining central fixation. Thus, LtR changed the time of target presentation and provided an interval for advance acquisition and reach preparation, in addition to separating the eye and hand cues. Actual cue times were not logged on a trial-by-trial basis. The standard task order was L&R, LO, LtR, RO; one control completed RO before LtR.

## Apparatus configurations and acquisition

The modular platform comprised an eye tracker, hand-position sensor, visual target display, and computer-controlled cue delivery and acquisition. Task logic and instructions were retained when the platform was updated. In both configurations, the position sensor was attached to the dorsum of the hand. In the supported configuration (controls and Cohort A), the arm rested on an air sled, and targets were ±7.5 and ±15 cm. In the unsupported configuration, participants reached without the sled; three used scaled targets spanning approximately 8.6–17.6 cm. Empirical hand-position updates occurred at approximately 8.6 ms intervals with support and 34–39 ms without support (recorded rows 17–20 ms); eye sample intervals were approximately 2.2–2.3 and 2.0 ms, respectively. The earlier configuration aligned separate computer clocks using trial triggers; the later configuration used one clock. Neither displayed an online hand cursor during reaching. The supported configuration displayed the reach path after the trial; the unsupported configuration displayed the cursor and target for up to 1 s after the trial. The LtR-to-RO pause was 16–26 min in 11 of 13 supported sessions and approximately 0.1 min in the unsupported sessions. Eye calibration procedures differed and flagged amplitude data were unreliable in some participants.

Eye and hand traces were processed using laboratory-developed detection software and common manual-review procedures. Main saccade and reach onsets and ends were annotated; saccade onset came from smoothed traces or manually marked raw samples. The accepted dataset comprised 392 L&R trials (199 controls, 110 Cohort A, 83 Cohort B), 396 LO trials (200, 106, 90), 407 LtR trials (199, 106, 102), and 471 RO trials (237, 134, 100), totaling 1,666 trials. Accepted fractions of recorded trials for controls, A and B were approximately 85%, 69%, 76% (L&R); 80%, 67%, 75% (LO); 79%, 67%, 75% (LtR); and 98%, 90%, 93% (RO). An audit indicated poorer reaches among rejected stroke trials; accepted-trial estimates may therefore understate impairment.

## Behavioral outcomes

Saccade reaction time ($T_e$) was measured from the programmed eye cue to the marked main saccade onset, and reach reaction time ($T_h$) from the programmed hand cue to reach onset. Participant-level medians and unscaled median absolute deviations (MAD = median absolute deviation from the participant’s median) summarized latency and latency variability. For concurrent execution, the onset interval $D = T_h - T_e$ quantified relative timing; positive values indicate eye-first initiation and negative values indicate hand onset before the marked main saccade. We summarized median $D$, interval MAD, and trialwise Spearman correlations. A shuffle benchmark randomly permuted paired latencies within each participant and compared observed interval MAD with the shuffled benchmark. Sensitivity analyses harmonized supported-configuration hand-onset timing to the coarser unsupported sampling grid (36 ms and 72 ms) and restricted saccade annotations to the smoothed trace.

Spatial outcomes comprised primary and final signed gain (displacement along the target axis divided by signed target distance), absolute radial gain error ($|\text{gain} - 1|$), and within-target gain variability (MAD after removing target-specific medians). Gain = 1 indicates intended displacement; values above and below unity indicate overshoot and undershoot. Two-dimensional (2D) reach displacement error was the Euclidean norm of the difference between the marked hand displacement vector and the intended target-displacement vector, in cm. Reconstruction required agreement with marked horizontal gain (absolute discrepancy $\leq 0.05$) and at least three valid trials per participant. This is displacement error, not absolute endpoint-to-target distance unless actual and specified starts coincide. Reach duration, peak speed, and completion time were also assessed; completion was referenced separately to the hand cue and target presentation. In RO a detected large gaze shift meant gaze moved more than halfway to the target for at least 100 ms. Analyses additionally restricted RO to trials satisfying available fixation and eye-quality criteria; those criteria do not establish perfect fixation.

## Condition contrasts: costs and benefits

For spatial error, we used concurrent reaching as the common reference for sequential reaching (LtR−L&R) and reaching under instructed fixation (RO−L&R). A secondary contrast (LtR−RO) compared advance viewing with instructed fixation. For saccade latency, we compared both coordinated conditions with looking alone and sequential with concurrent execution. For latency, error, and variability, we defined a contrast as the first condition minus the reference condition, so that a positive value denotes a performance cost and a negative value denotes a benefit on that measure. Signed gain was not interpreted using this direction convention; deviation from unity and gain variability index accuracy and precision separately. A shorter latency is not necessarily better if it is accompanied by diminished accuracy.

Participant-level median differences were computed directly from paired condition summaries. Proportional differences were calculated for each participant as $100 \times (\text{test} - \text{reference})/\text{reference}$ before taking the cohort median, rather than computing percentages from cohort medians. Group medians of condition-specific outcomes are retained for description only. The full contrast matrix includes latency, MAD, movement duration, peak speed, gain and spatial variability where reliable; eye amplitude quality flags limit some spatial analyses. Target-matched sensitivity comparisons use common signed target distances within participants. Additional kinematic sensitivity analyses match target, peak speed and duration, reporting geometric-mean error changes rather than median errors; these are conditional descriptive contrasts, not estimates of an independent biomechanical effect.

For saccade latency, distributional analysis compared LtR with L&R and LO at multiple within-participant percentiles. Latencies below 35 ms were displayed or floored at 35 ms only for cumulative-distribution visualization and percentile-ratio computation. The fraction of LtR trials exceeding the participant’s LO 90th percentile indexed late responses. We examined associations of latency and MAD contrasts on absolute and proportional scales. To assess timing–spatial relationships, we correlated participant-level proportional and absolute error changes (LtR versus L&R) with latency changes, completion-time changes, and concurrent interval MAD. Pooled and stroke-only Spearman correlations, and cohort-adjusted rank associations, were exploratory. Trial-level analyses estimated one Spearman correlation per participant between timing and same-trial 2D displacement error after accounting for participant-specific signed target medians; concurrent absolute interval deviation and sequential saccade-end-to-reach-onset lead were focal timing measures. Participant-specific correlations were compared across cohorts.

Individual response profiles were defined as the paired changes in median 2D displacement error for LtR and RO relative to L&R, with continuous absolute and proportional values retained. Directional counts describe numerical improvement, not clinical responder status; no meaningful response threshold was established. For the five unsupported participants, exploratory percentile intervals were computed from 20,000 resamples of accepted error trials within each participant, condition and signed target, preserving the observed trial count in each target stratum. For each resample, the L&R median error was subtracted from the median error for each comparison condition. These intervals quantify conditional sampling uncertainty, not repeat-session reliability. Within-cohort and pooled correlations were repeated using absolute change and leave-one-participant-out sensitivity; proportional changes and log ratios have identical ranks for strictly positive reference and test errors. To examine coupling induced by the shared L&R reference, 10,000 random approximately equal, target-balanced partitions of each participant’s L&R trials provided separate median reference estimates for the LtR and RO contrasts. The resulting correlation distribution is a descriptive sensitivity analysis, not an independent replication or confidence interval. Actual onset intervals used reach onset minus marked saccade onset and leads used reach onset minus marked saccade offset; neither verifies fixation or gaze acquisition.

## Bayesian models of paired latency

To separate the contribution of marginal effector variability from shared fluctuations during concurrent trials, we fit a hierarchical additive shared-process model:

$$T_{eij} = \mu_{ei} + Z_{ij} + \varepsilon_{eij} \quad \text{and} \quad T_{hij} = \mu_{hi} + Z_{ij} + \varepsilon_{hij}$$

Participant i and trial j index the paired reaction times, Z represents a zero-centered shared fluctuation, and $\varepsilon_e$ and $\varepsilon_h$ denote zero-centered independent effector-specific fluctuations. In the Gaussian model, the three components are mutually independent with participant-specific scales. Under the equal-loading assumption, $Var(D) = \sigma_e^2 + \sigma_h^2$ and $Cov(T_e,T_h) = \sigma Z^2$. The hierarchy estimates typical cohort-level component scales on the log scale; posterior stroke-to-control scale ratios and central 95% credible intervals (CrIs) quantify group differences. The nonnegative shared covariance and equal loadings are model assumptions rather than observed neural processes. A Student-t variant (4 degrees of freedom) and prior-sensitivity analyses assessed robustness.

As a complementary analysis without the nonnegative-covariance constraint, we modeled paired $T_e$ and $T_h$ using a bivariate Gaussian or bivariate Student-t likelihood with participant-specific location, marginal scales and correlation $\rho$. The hierarchy used log marginal scales and Fisher-transformed correlations $z = atanh(\rho)$, normally distributed about cohort-level means with a common between-participant dispersion for each parameter. Priors on group log scales were $N(\log(100 \text{ ms}), 2^2)$, on group z were $N(0, 1^2)$, and on between-participant variances were inverse-gamma (shape 2, scale 0.25); participant locations had flat priors. Metropolis-within-Gibbs sampling used four chains of 40,000 iterations, discarding the first 10,000 and retaining every tenth iteration. We examined prior sensitivity (group z prior SD 0.5 or 2), posterior predictive checks of interval MAD, and simulation-based recovery using the observed participant/trial-count structure. Student-t likelihood scales are not marginal SDs; with four degrees of freedom the marginal SD equals the scale multiplied by $\sqrt{2}$, so within-model scale ratios are unchanged. The unconstrained model's correlation is descriptive and does not by itself identify shared neural input.

## Statistical analysis

The participant, not the trial, was the unit for empirical group comparisons. Two-sided exact rank-sum/permutation tests compared supported stroke participants with controls; unsupported comparisons were exploratory and unmatched. Group-median differences, participant-resampling bootstrap 95% confidence intervals (CIs), and Cliff’s delta are reported where available. Rank-sum tests evaluate distributional differences, whereas bootstrap CIs estimate differences in medians; their conclusions need not coincide. Within-participant contrasts provide exploratory group-by-condition comparisons. We report nominal p values; none of the 24 focal tests in the earlier paired contrast family survived Holm adjustment. No hierarchy was prospectively registered; the primary controlled comparison and focal outcomes organize interpretation, not confirmatory inference. We emphasize effects, individual trajectories and uncertainty

Clinical analyses were restricted to the ten stroke participants. We compared mean affected UE FMS by exact permutation over the 252 possible allocations of five participants per group and calculated pooled Spearman correlations with four focal outcomes: L&R interval MAD, L&R reach latency MAD, LtR−LO saccade latency cost, and L&R 2D displacement error. Separate ordinary least-squares regressions estimated the Cohort B minus Cohort A mean outcome difference before and after adjustment for centered FMS (per 10 points) under additive linear effects and common residual variance; t-based 95% CIs are presented. These analyses assess attenuation of the observed difference after accounting for recorded affected UE FMS, not causal effects of support or severity.

# Results

## Behavioral performance across the four conditions

Table 2 describes condition-specific cohort medians, whereas Table 3 reports participant-level paired contrasts. Relative timing variability, saccadic initiation costs and reaching error varied with stroke status and task demands. The paired estimates distinguish changes experienced by individuals from differences in cohort summaries.

**Table 2. Condition-by-outcome summary of available numerical results.**

| Outcome | Condition | Controls (n = 8) | Cohort A (n = 5) | Cohort B (n = 5) |
| --- | --- | --- | --- | --- |
| Saccade latency (ms) | LO | 166 | 159 | 167 |
| | L&R | 162 | 230 | 197 |
| | LtR | 179 | 527 | 177 |
| Saccade latency MAD (ms) | L&R | 30 | 67 | 47 |
| Reach latency MAD (ms) | L&R | 52 | 52 | 127 |
| Eye–hand onset interval (ms) | L&R | 406 | 345 | 506 |
| Eye–hand interval MAD (ms) | L&R | 57.9 | 107.8 | 91.8 |
| 2D reach displacement error (cm) | L&R | 1.46 | 1.98 | 3.10 |
| | LtR | 1.47 | 3.13 | 1.95 |
| | RO | 1.66 | 3.16 | 2.42 |
| Final hand gain | L&R | 0.96 | 0.91 | 0.85 |
| Absolute radial hand gain error | L&R | 0.09 | 0.17 | 0.18 |
| Hand gain variability (MAD) | L&R | 0.04 | 0.10 | 0.06 |
| LtR saccades later than own LO 90th percentile (%) | LtR | 26.6 | 80.0 | 15.4 |
| Detected large gaze shifts (%) | RO | 21 | 13 | 35 |

Values are cohort medians of participant summaries. Controls and Cohort A used the sled. Cohort B reached without support.

## Instability of relative timing during concurrent coordination

The median eye–hand onset interval remained eye-first in all three groups (406 ms in controls, 345 ms in Cohort A, and 506 ms in Cohort B); comparisons with controls did not provide clear evidence of a median shift ($p = .52$ and $.17$, respectively). In contrast, the dispersion of relative timing was greater in both stroke cohorts. In Cohort A, median participant MAD was 107.8 ms versus 57.9 ms in controls (difference 49.9 ms, 95% CI 1.0–156.3; $p = .030$; Cliff’s $\delta = .75$). Cohort B also showed a higher median MAD (91.8 ms; descriptive difference from controls 33.9 ms, 95% CI 20.8–227.7; nominal $p = .011$), although the latter comparison was not configuration matched (Figure 2).

Harmonizing supported-configuration hand onsets to a 36-ms grid yielded interval MADs of 60.2, 109.1 and 91.8 ms in controls, Cohort A and Cohort B; similar patterns were observed with a 72-ms grid. Restricting to smoothed-trace saccade annotations yielded MADs of 49.8, 121.5 and 95.4 ms (nominal $p = .045$ and $.011$). The increased dispersion was therefore not readily explained by hand-onset sampling or mixed saccade annotation alone.

In 11 accepted L&R trials, hand onset preceded the marked main saccade (0/199 controls, 7/110 Cohort A, 4/83 Cohort B); eight reversals exceeded 50 ms. These events occurred in three participants, with three traces raising questions about the main-saccade designation or an earlier small eye movement. Removing ambiguous events did not change the pattern materially; excluding all 11 reversals attenuated the Cohort A comparison (MAD 77.9 ms, $p = .065$). These events demonstrate marked-order reversals, not necessarily manual initiation before any target-directed gaze shift. Relative timing dispersion is the more general behavioral observation.

## Saccade latency with a shared cue and separate movement cues

In the matched groups, isolated saccades had similar median latencies (166 ms controls, 159 ms Cohort A). During L&R, cohort medians were 162 and 230 ms. The median within-participant L&R−LO latency contrasts were +2.7 and +32.8 ms, respectively (nominal $p = .045$); Cohort B showed +22.5 ms. The greater cost of concurrent execution in Cohort A was modest relative to the sequential cost (Figure 3).

Separation of the effectors produced a substantially larger oculomotor cost for Cohort A (Figure 3). Median saccade latency in LtR was 527 ms, versus 230 ms in L&R and 159 ms in LO. Median within-participant LtR−L&R latency cost was 282.3 ms in Cohort A versus 11.8 ms in controls (between-group median difference 270.5 ms, 95% CI 10.8–375.6; nominal $p = .011$; Cliff’s $\delta = .85$). Relative to LO, the median costs were 350.1 and 23.2 ms (difference 326.9 ms, 95% CI −1.7–402.2; nominal $p = .019$; $\delta = .80$). All five Cohort A participants showed a positive LtR−LO cost, and four exceeded the observed control range.

In Cohort B, median saccade latencies were 197 ms during L&R, 177 ms during LtR and 167 ms during LO. Despite the requirement to respond to two distinct movement cues, participants initiated gaze slightly earlier during LtR than during L&R (median paired change, −23.0 ms) and at nearly the same latency as during LO (−2.6 ms). These contrasts summarize differences calculated within participants and therefore need not equal differences between cohort medians. The direction of the L&R comparison suggests a possible timing advantage, although the magnitude and consistency of any benefit remain uncertain.

Sensitivity analyses excluding 38 LO trials with hand displacement exceeding 2 cm or LO onset marks considered likely incorrect left the primary LtR−LO comparison essentially unchanged ($p = .019$ after the displacement exclusion). In the smoothed-trace-only subset, the LtR−LO contrast remained larger in Cohort A ($p = .045$), whereas LtR−L&R was weaker ($p$ approximately .17).

These checks support the isolated-saccade reference while leaving cue timing, annotation, and order effects unresolved.

### Table 3. Paired task contrasts for saccadic latency and reaching displacement error.

| Contrast / outcome | Controls | Cohort A | Cohort B | A vs controls, p |
| --- | --- | --- | --- | --- |
| Saccade latency (ms): L&R−LO | 2.7 | 32.8 | 22.5 | .045 |
| Saccade latency (ms): LtR−LO | 23.2 | 350.1 | −2.6 | .019 |
| Saccade latency (ms): LtR−L&R | 11.8 | 282.3 | −23.0 | .011 |
| Saccade latency MAD (ms): L&R−LO | −0.6 | 23.8 | 18.5 | .524 |
| Saccade latency MAD (ms): LtR−LO | 22.8 | 220.9 | 11.8 | .065 |
| Saccade latency MAD (ms): LtR−L&R | 17.3 | 191.8 | 7.9 | .045 |
| 2D error (cm): LtR−L&R | +0.164 (+11.0%) | +1.091 (+43.6%) | −0.004 (−0.1%) | .065 |
| 2D error (cm): RO−L&R | +0.214 (+18.4%) | +1.114 (+54.6%) | −0.626 (−26.9%) | .222 |
| 2D error (cm): LtR−RO | −0.221 (−19.1%) | −0.242 (−11.0%) | +0.002 (+0.1%) | .943 |

*Entries are medians of participant-level differences; spatial percentages are separately calculated median participant-level proportional changes. Positive values indicate longer latency, greater variability or greater error. Nominal p values compare Cohort A with controls; no prospective testing hierarchy was registered.*

### Temporal precision and the distribution of separation costs

Sequential execution affected temporal variability as well as median latency. The median within-participant LtR−L&R saccade MAD differences were 17, 192 and 8 ms in controls, Cohort A and Cohort B, respectively (nominal $p = .045$ for controls versus Cohort A). Relative to LO, the corresponding MAD differences were 23, 221 and 12 ms ($p = .065$). Differences in proportional variability costs were less clear ($p = .284$ for LtR/L&R and .065 for LtR/LO in the matched comparison). This indicates that temporal separation in Cohort A was associated with broader saccade latency distributions in absolute units, but does not establish an independent increase in variability beyond slower timing.

In Cohort A, the broad latency shift was apparent even among early responses. Relative to LO, the median participant 10th-percentile difference was +90 ms versus −21 ms in controls ($p = .006$). The corresponding median ratios were approximately 2.00 and 0.77, and sequential-to-isolated latency ratios in Cohort A increased from approximately 2.0 at the 25th percentile to 3.0 at the 90th percentile. The proportion of LtR saccades later than each participant’s LO 90th percentile was 80.0% in Cohort A, 26.6% in controls, and 15.4% in Cohort B ($p = .030$ in the matched comparison). These patterns suggest distribution-wide slowing, with disproportionate effects on later responses rather than only a small subset of extreme latencies.

Across individuals, changes in latency and latency MAD were strongly associated on absolute scales (Spearman $\rho$ approximately .85–.86 pooled and .83–.86 in the matched sample); proportional changes were also associated. Because both quantities come from the same trials, rescaling a latency distribution can increase both without an additional noise process. Paired reach latency changes (LtR−L&R) were −22, +194 and +133 ms in controls, A and B, and corresponding MAD changes were +56, +60 and +80 ms (Figure 3). The duration and peak-speed contrasts did not provide compelling group differences; the small samples preclude equivalence conclusions. Median changes in reach completion from the hand cue were +65,

+272 and −289 ms; from target onset they were +1,065, +1,272 and +711 ms. Thus even the shorter cue-relative completion in Cohort B did not offset the nominal waiting interval.

## Spatial error relative to concurrent reaching

In controls, median 2D reach displacement error was 1.46 cm during L&R, 1.47 cm during LtR and 1.66 cm during RO. In Cohort A, corresponding medians were 1.98, 3.13 and 3.16 cm; in Cohort B, 3.10, 1.95 and 2.42 cm. In the matched comparison the L&R and LtR error distributions differed (nominal $p = .003$ and .011); RO was less clear ($p = .093$). The L&R comparison remained evident after excluding C22/P07 ($p = .012$). Across groups, 389 L&R, 403 LtR and 469 RO trials met criteria for usable 2D displacement measures.

Paired changes (Figure 4; Table 3) show that all five Cohort A participants had greater error during LtR than L&R (median +1.09 cm, +43.6%); controls had a smaller median increase (+0.16 cm, +11.0%). The between-group median difference was +0.93 cm (bootstrap 95% CI −0.11 to 1.88; nominal $p = .065$). Cohort B exhibited heterogeneous changes, with a median of −0.004 cm (−0.13%), despite a substantially smaller LtR group median. The exploratory B versus A contrast was −1.10 cm (nominal $p = .032$), but weakened when matching signed target distances ($p = .222$).

For RO relative to L&R, median paired changes were +0.21, +1.11 and −0.63 cm in controls, Cohort A and Cohort B. For LtR relative to RO, the median paired changes were −0.22, −0.24 and +0.002 cm, respectively. The matched comparison yielded nominal $p = .222$ and .943, respectively. Thus Cohort B exhibited a descriptive benefit of reaching alone relative to concurrent execution, but no systematic within-participant advantage of sequential over isolated reaching. Different participants may experience different costs and benefits.

The L&R signed final hand gains were 0.96, 0.91 and 0.85 for controls, Cohort A and Cohort B, respectively; absolute radial gain errors were 0.09, 0.17 and 0.18. Gain dispersion was elevated in the stroke cohorts. Final gaze gain, absolute radial eye error and isolated-saccade primary gain and precision also varied, but did not yield a uniform group pattern, particularly in sensitivity analyses of Cohort B. Thus the 2D error finding complements, rather than duplicates, radial gain and gain precision.

In RO, detected large gaze shifts occurred on median individual percentages of 21%, 13% and 35% of checked trials in controls, A and B. Of 471 accepted RO trials, 413 were checked and 96 had detected large shifts; 257 met the checked, no-large-shift and unflagged-eye criteria. In the restricted analysis, the evidence for a sequential advantage in B did not strengthen (only three B participants contributed to that contrast). In Cohort A, removing concurrent gaze continued to be associated with greater error. Comparisons conditional on gaze shifts were observational and based on limited trials; instructed fixation does not ensure that a participant relied solely on peripheral vision.

## Relationship between temporal variability and spatial performance

Individual profiles suggested that the stability of concurrent eye–hand onset timing and the latency cost of temporal separation do not always vary together. For example, one Cohort A participant showed a large interval MAD (approximately 165 ms) and a large LtR−LO latency cost (320 ms), whereas another had a more typical interval MAD (61 ms) but a large cost (416 ms). A third showed a high interval MAD (214 ms) with a modest cost (22 ms). In Cohort B, two participants with interval MADs of 286 and 255 ms exhibited LtR−LO latency contrasts of approximately +143 and −40 ms, respectively. The examples are illustrative; one estimate rests on only ten L&R trials and one participant was designated for sensitivity exclusion.

The baseline association of interval MAD with concurrent absolute radial gain error was positive in Cohort A but absent in Cohort B; five participants per cohort make these correlations unstable. More importantly, concurrent interval MAD did not predict proportional LtR−L&R 2D error change across participants ($\rho = .01$, $p = .981$; stroke only $\rho = -.49$, $p = .155$). These are distinct estimands: baseline error, within-trial timing–error dependence, and response to changing task conditions.

Across participants, greater saccadic latency cost in LtR versus L&R covaried with greater proportional reach error cost ($\rho = .66$, nominal $p = .004$; stroke only $\rho = .79$, $p = .009$; cohort-adjusted stroke rank association .70; Figure 5A). Stroke-only associations with reach latency and cue-relative completion-time changes were .79 ($p = .009$) and .87 ($p = .002$), respectively. Absolute-error correlations were weaker: reach latency $\rho = .59$, $p = .074$ and target-relative completion $\rho = .69$, $p = .029$ in stroke. These overlapping timing measures and exploratory tests do not establish an independent or causal predictor. Across all participants, concurrent interval MAD was also weakly related to four latency/spread costs of sequencing; temporal stability and the costs of changing task demands need not be interchangeable.

Trial-level associations (Figure 5B) differed descriptively: participant-specific correlations between absolute interval deviation and 2D error were generally positive in controls, more heterogeneous and often negative in Cohort A, and variable in Cohort B. The nominal rank-sum comparisons with controls were $p = .030$ and .045, respectively (B versus A $p = .841$); the B comparison is unmatched. In contrast, correlations between sequential saccade-end-to-reach-onset lead and error were heterogeneous, without a consistent advantage of longer gaze lead. Target-matched and kinematically matched geometric-mean error contrasts attenuated the supported cohort effect; however, speed and duration can themselves be consequences of task condition, so conditioning on them cannot identify a causal effect of mechanics.

## Individual response profiles and coordination demands

Comparing both alternative tasks against L&R revealed heterogeneous individual response profiles (Figure 6A). Three of eight controls and three of five unsupported participants showed any numerical decrease in LtR error, and the same counts improved in RO; two participants in each group improved in both. Neither alternative reduced error for any of the five supported stroke participants using the unadjusted participant medians. These counts depend on the magnitude criterion: at an illustrative 5% threshold, two unsupported participants improved in both conditions, but at 10% only one did. No clinical threshold was established.

One unsupported participant (P_05) exhibited the most marked dual-task contrast: error fell from 3.10 cm in L&R to 1.53 cm in LtR and 1.53 cm in RO (approximately 51% in each; paired changes −1.57 cm, with conditional 95% bootstrap intervals −4.22 to −0.81 and −4.16 to −0.78 cm, respectively). Signed-target matching retained both improvements (−1.31 and −0.95 cm), and the RO difference remained −1.66 cm after restriction to 19 checked, no-large-shift, unflagged-eye trials. P16 showed smaller decreases (−0.15 and −0.63 cm); both bootstrap intervals included zero and the LtR difference attenuated to −0.03 cm with target matching. No reliable fixation-restricted RO estimate was available for P16. PAT8 improved in RO (−1.26 cm, interval −2.18 to −0.38) but not LtR (+0.51 cm); the RO difference attenuated to −0.19 cm after the fixation restriction. P15 had negligible LtR change (−0.004 cm) and greater RO error, and P18 showed increased errors in both alternative tasks. These illustrative profiles (Figure 6C) do not establish reproducible responder subgroups.

The two unsupported participants with numerical improvements in both spatial contrasts also shortened saccade and reach initiation latencies in LtR relative to L&R. P_05 and P16 had reach latency changes of −480 and −236 ms, saccade latency changes of −32 and −133 ms, and hand-cue-relative completion changes of −536 and −289 ms, respectively. The remaining three participants had longer reach initiation latencies (+133 to +198 ms). Within Cohort B, Spearman associations of proportional LtR error change with saccade latency, reach latency and cue-relative completion changes were .60, .90 and .80, respectively (Figure 6B,D). All three were unchanged on the absolute error scale; leave-one-out reach-latency correlations ranged from .80 to 1.00. In Cohort A, the corresponding proportional associations were .80 but absolute associations were −.10, demonstrating sensitivity to the error scale. Across all ten stroke participants, absolute-error associations for eye RT, reach RT and cue-relative completion were .65, .59 and .68; leave-one-out ranges were .53–.83, .43–.90 and .57–.92. The association is descriptive rather than prospective prediction. Both unsupported participants took longer from target onset to task completion (+464 and +711 ms), despite improvements after the hand cue.

The proportional changes in LtR and RO error were correlated across all participants ($\rho = .70$), all stroke participants (.75) and Cohort B alone (.70), but both used the same L&R reference. Repeating the comparison with separate randomly partitioned L&R estimates reduced the median proportional correlation to .45, .54 and .40, respectively. For Cohort B the central 95% of split correlations ranged from −.30 to .90; the absolute-change median was .20 (range −.50 to .80 for the central 95%). Thus common-reference variability may inflate the apparent shared benefit, and the data cannot establish a common response phenotype.

Actual timing profiles further qualify an interpretation based on temporal separation alone. All five unsupported participants increased the median interval from marked saccade offset to reach onset in LtR; P_05 had the shortest sequential lead (901 ms), with interval MAD increasing from 92 to 310 ms, despite reduced spatial error. P16’s sequential lead was 1,435 ms and its onset-interval MAD decreased from 255 to 137 ms. Their contrasting changes in interval variability indicate that greater spatial accuracy need not coincide with more consistent relative timing. These measures rely on marked main saccade offset rather than verified target dwell.

The two individuals with numerical improvements in both spatial contrasts differed markedly at baseline: affected UE FMS 45 versus 66, time since stroke 28.6 versus 6.9 months, concurrent interval MAD 92 versus 255 ms, and concurrent displacement error 3.10 versus 2.10 cm. Their median concurrent reach durations were 1,031 and 1,160 ms, respectively. The common feature was reduced cue-relative reach initiation latency, not a uniform clinical or baseline timing profile. Given the small sample, the clinical contrasts are illustrative and cannot identify predictors.

## Computational analysis: sources of concurrent timing variability

Median participant-level L&R eye latency MADs were approximately 30, 67 and 47 ms for controls, Cohort A, and Cohort B; hand latency MADs were 52, 52 and 127 ms. The identity $Var(T_h - T_e) = Var(T_h) + Var(T_e) - 2Cov(T_e, T_h)$ shows that larger relative timing dispersion can arise from increases in marginal variability, reductions in covariance, or both. The empirical shuffle benchmark and trialwise correlations did not resolve a difference in coupling: median observed-to-shuffled MAD ratios were .91, .96 and .99, and median participant Spearman correlations were .25, .16 and .12; nominal group tests were inconclusive.

Hierarchical Bayesian modeling (Figure 7) supported increased hand timing variability. Under the Gaussian shared-process model, the posterior hand-specific scale ratios relative to controls were 2.56 (95% CrI 1.25–5.16) in Cohort A and 2.74 (1.35–5.70) in Cohort B. Eye-specific scale ratios were 2.01 (.89–4.68) and 2.21 (.93–5.10), respectively; shared-scale ratios were .34 (.02–1.70) and .55 (.02–2.26). The heavy-tailed variant likewise supported greater hand-specific scale (2.28, CrI 1.15–4.42; and 2.96, 1.50–5.93). Inferences for the shared scale were less precise and sensitive to weak identification. The Cohort B estimates should be interpreted as descriptive model comparisons against unmatched controls.

The unconstrained Gaussian bivariate model yielded typical marginal hand scale ratios of 2.25 (1.18–4.29) and 2.42 (1.28–4.55) for Cohorts A and B; the Student-t model gave 2.03 (1.08–3.78) and 2.66 (1.43–4.90). Typical Gaussian correlations were .269 (95% CrI .040–.471) in controls, .015 (−.296–.312) in Cohort A and .047 (−.271–.364) in Cohort B. Differences from controls were −.255 (−.630–.124) and −.218 (−.594–.172). Typical Student-t correlations were .255, .080 and .112, also with intervals compatible with multiple directions of change. Thus the lower correlation point estimates did not resolve whether shared timing or covariance was reduced. Hierarchically estimated scales are not equivalent to raw participant median MADs because the models use the full paired distributions and partial pooling.

Posterior predictive intervals contained the observed interval MAD for 15/18 participants with the Gaussian model and 17/18 with the Student-t model. Median predicted-to-observed MAD ratios were 1.26 and 1.00. Recovery simulations using the observed participant/trial-count structure detected a simulated correlation difference of −.4 in only 57% and 43% of comparisons, depending on cohort. These checks favor an interpretation involving increased hand timing variability but show that the sample cannot reliably resolve moderate changes in covariance. The Bayesian models characterize concurrent behavior; they do not explain the task-dependent spatial-error changes directly.

## Clinical performance across stroke cohorts

Affected UE FMS distributions overlapped across cohorts (Table 1). The median scores were 60 (51–66) in Cohort A and 62 (45–66) in Cohort B. Because Cohort B included scores of 45 and 49, the mean was lower despite its higher median (57.0 vs. 60.2; difference −3.2, exact permutation $p = .571$). Cohort B also had longer and more variable time since stroke. The cohorts cannot be characterized as clinically matched or as distinct severity-defined groups.

Despite similar median affected UE Fugl–Meyer scores, Cohort B took longer than Cohort A on both timed clinical assessments (Table 1). Median right-hand Jebsen time was 96.4 versus 80.3 s, a difference of 16.1 s (20% longer). Median King–Devick time was 86.0 versus 75.0 s, a difference of 11.0 s (15% longer). These descriptive comparisons use Cohort A as the reference. Ranges overlapped on both tests, and King–Devick scores were available for only three of five participants in Cohort A versus all five in Cohort B.

Pooled across ten stroke participants, correlations between affected UE FMS and the four focal outcomes were small: L&R interval MAD $\rho = -.006$ ($p = .987$), L&R reach latency MAD $\rho = .166$ ($p = .647$), LtR−LO saccade latency cost $\rho = -.227$ ($p = .528$), and L&R 2D displacement error $\rho = -.067$ ($p = .853$). A complementary exploratory analysis of 13 FMS associations yielded no nominal $p$ below .05; the strongest absolute association was with signed final hand gain ($\rho = .485$, $p = .156$). These imprecise estimates cannot establish independence from clinical motor impairment.

For proportional LtR−L&R error change, the stroke-only association with affected UE FMS was $\rho = .18$ (nominal $p = .627$; within-cohort rank association −.18, $p = .662$). Jebsen and King–Devick associations were also inconclusive ($\rho = -.24$ and $-.36$). Chronicity ($\rho = -.66$) and baseline reach duration ($\rho = -.78$) showed exploratory associations that were attenuated after cohort adjustment. They do not establish a severity-by-support interaction.

Adjustment for FMS did little to attenuate the cohort difference in saccadic separation cost (Table 4): the unadjusted Cohort B minus Cohort A mean difference in LtR−LO latency was −276 ms (95% CI −455 to −97) and the adjusted difference was −298 ms (−478 to −118). The FMS slope was −69 ms per 10 points (−193 to 54). Adjusted estimates for other outcomes were imprecise. These regressions do not address effect modification by severity or mechanical support and cannot disentangle acquisition configuration from participant heterogeneity.

**Table 4. Exploratory adjustment of cohort differences for affected UE FMS.**

| Outcome | Unadjusted B−A (95% CI) | FMS-adjusted B−A (95% CI) | FMS slope per 10 points (95% CI) |
| --- | --- | --- | --- |
| L&R interval MAD (ms) | 33 (−89, 155) | 36 (−100, 172) | 9 (−84, 102) |
| L&R reach latency MAD (ms) | 40 (−59, 138) | 41 (−70, 151) | 3 (−73, 79) |
| LtR−LO saccade cost (ms) | −276 (−455, −97) | −298 (−478, −118) | −69 (−193, 54) |
| L&R 2D displacement error (cm) | 0.33 (−1.71, 2.36) | 0.38 (−1.90, 2.66) | 0.17 (−1.39, 1.73) |

*One observation per stroke participant (n = 10). Estimates are mean differences, not group median differences. Confidence intervals are model based; no multiplicity correction. Configuration and cohort are confounded.*

# Discussion

The prolonged interval between saccade and reach onset observed in our earlier study (Rizzo et al., 2017) motivated the present manipulation of cue timing. The two experiments distinguish the timing participants adopt in response to a common cue from the timing demands imposed by separate instructions. In the present concurrent task, the clearest group difference concerned the consistency of the onset interval across trials. We found no clear evidence of a systematic shift in its median. Separating the cues also changed target onset and the time available for preparation, so the sequential condition cannot be interpreted as a direct reproduction of the earlier timing pattern.

The major behavioral observations were increased relative timing dispersion, a substantial sequential saccade-initiation cost in the matched stroke cohort, and task-dependent reaching-error changes. All supported stroke participants exhibited greater error with sequential than concurrent execution, but the between-group contrast was imprecise. Unsupported stroke participants did not exhibit a systematic paired improvement with sequencing; instead, their responses were heterogeneous. The exploratory timing–accuracy analyses suggest that the costs of coordination may extend beyond initiation latency to the spatial effectiveness of movement.

## Coordination as a source of facilitation and interference

The comparison against isolated actions reveals information not captured by concurrent performance alone. In the matched configuration, introducing a reach was associated with a greater saccadic latency contrast in Cohort A, while preparing a delayed reach task produced a markedly larger cost. The preserved speed of isolated saccades makes a generalized oculomotor slowing account insufficient. Instead, the task context may influence the selection or release of a gaze response when a manual action must also be prepared. This is consistent with the possibility that after stroke, a shared task goal facilitates the concurrent organization of the two effectors, whereas instructions to separate those actions introduce additional demands on preparation, temporal expectation, or selective action initiation.

The reach-only comparison helps separate the costs of coordinating both effectors from those of sequencing. Cohort B exhibited descriptively lower error when reaching under instructed fixation than during concurrent movement, but no typical paired improvement from sequential reaching relative to reaching alone. The present design cannot isolate foveation, preparation time, cue structure, or the selection effects associated with fixation compliance. Prospective manipulation of target preview and movement cues is needed. The individual profiles illustrate this distinction: P_05 showed similarly large changes in both alternatives, whereas PAT8 improved only in RO. The former pattern is compatible with reduced demands of concurrent effector coordination, even if target foveation is not required; the latter suggests that introducing a preceding eye movement can itself carry a cost. Neither pattern identifies a mechanism, especially given incomplete fixation verification and the shared-reference sensitivity. Controls also exhibited mixed profiles, so heterogeneity itself is not specific to stroke.

## Arm support and the organization of reaching

The use of an air sled reflected a potential trade-off between reducing antigravity demands and preserving sensitivity to changes in performance across cueing conditions. Forearm support may reduce the contribution of proximal weakness to endpoint error. In individuals with relatively preserved motor function, constraints on interjoint coordination could also attenuate or modify the spatial consequences of advance gaze acquisition. The substantial difference between concurrent and sequential error in Cohort A indicates that task-dependent variation remained evident with support. Whether the apparatus altered the magnitude or direction of that difference cannot be determined from the present design.

The acquisition configurations differed in more than the presence or absence of arm support, although the position sensor was attached to the dorsum of the hand in both configurations. The air sled reduced antigravity demands, whereas participants in the unsupported configuration sustained the arm without assistance. Differences in arm support may alter proximal stabilization, joint coordination, friction and movement kinematics. In addition, some unsupported participants reached to different target eccentricities. As a result, equal task instructions did not guarantee equivalent biomechanical or sensory demands.

The unsupported cohort exhibited little median saccadic cost during LtR: gaze onset was 23 ms earlier relative to the gaze cue than during L&R and within 3 ms of LO. The second cue instructed looking and the third instructed reaching. Although the task provided advance preparation time, the paired spatial findings do not support a systematic advance-viewing benefit. Cue-relative completion was descriptively shorter in LtR, but total completion from target onset was longer.

Concurrent execution could impose additional demands on arm stabilization and motor preparation, while mechanical support might change habitual interjoint coordination. A counterbalanced within-participant design varying arm support and cue timing independently, with target geometry and sensor placement held constant, would permit estimation of a support-by-cue interaction. Shoulder and elbow kinematics and gaze arrival would further clarify spatial consequences.

The median affected UE FMS scores were similar, but both cohorts were heterogeneous; the unsupported cohort included two comparatively lower scores and had longer and more variable chronicity. FMS-adjusted analyses did not explain the saccadic cost difference, but correspondence between the affected UE and the tested arm was not confirmed in every case and the models could not estimate an interaction with support. Residual sensorimotor capacity also involves sensory function, vision, cognition, and compensatory strategies that are not measured by a single motor score. An appropriately controlled within-person manipulation of arm support and cue timing with target geometry and sensor placement held constant would be required to test the biomechanical account directly.

The longer Jebsen and King–Devick times in Cohort B complicate a simple explanation based on higher baseline function. The FMS distribution and exploratory clinical associations do not establish that more mildly impaired participants benefit more from sequential execution. A contribution from mechanical demands remains a physiological hypothesis rather than an inference from the cohort comparison.

The clinical tests and experimental measures capture different aspects of performance. Completing a series of manual tasks on the Jebsen test differs from initiating a single reach, and rapid number naming on the King–Devick test involves visual scanning, attention and speech as well as eye movements. A longer King–Devick time can therefore coexist with prompt initiation of a single saccade. Given the overlapping scores and incomplete King–Devick data, the cohort summaries cannot establish whether the participants with slower clinical performance showed the largest reductions in reach error. A prospective study could test that prediction by varying the preview interval within each participant and measuring accuracy alongside total completion time.

## Temporal variability and spatial accuracy

The onset interval measures the lead of the eye movement over the hand movement. Target acquisition also depends on saccade duration and landing accuracy. Individuals with similar typical intervals may differ substantially in how predictably target information is available for motor planning and updating. Increased relative timing dispersion in both stroke cohorts persisted across sampling and annotation sensitivity analyses. Nevertheless, the presence of a prolonged, shortened, or reversed interval is not intrinsically pathological. In healthy participants, the temporal order of eye and hand actions can change with online correction demands (de Brouwer & Spering, 2022). Movement timing may reflect adaptation to uncertainty, task demands, or a particular participant’s residual motor capabilities.

The cross-participant and trial-level results suggest that the temporal organization of action and its spatial effectiveness may be altered after stroke. When task demand changed, larger timing costs tended to accompany larger spatial costs rather than the classic speed–accuracy trade-off. Manual initiation latency covaried with spatial cost across stroke participants, with the clearest descriptive within-cohort relationship in the unsupported participants. The contrasting individual interval-MAD changes and gaze leads argue against a mechanism in which simply extending or stabilizing the relative onset interval improves reaching. An alternative hypothesis is that changes in coordination demands alter the efficiency with which individuals prepare and release movements. Competition between effector-specific preparatory states, task-dependent gating, and uncertainty in visual and limb-state estimates are plausible mechanisms. Within concurrent trials, controls generally showed positive timing-deviation/error associations, whereas stroke participants exhibited heterogeneous, sometimes negative associations. Neither a negative association nor a weak association demonstrates compensation. Longer latency does not necessarily imply more effective preparation, and these exploratory associations are not causal or prospective predictors.

## Computational interpretation of effector-specific variability

Previous work in intact eye–hand coordination has used positive reaction-time correlations as evidence consistent with shared preparation or interaction (Gribble et al., 2002; Dean et al., 2011). Our results provide an important qualification. A decrease in correlation can arise from increased marginal variability even when the covariance attributable to common timing signals is unchanged. The equal-loading shared-process model makes this relationship explicit, since the shared component cancels from the onset interval while independent eye and hand fluctuations remain. Across Gaussian and heavy-tailed likelihoods and an unconstrained bivariate model, the evidence favored increased hand timing variability, whereas estimates of shared-scale differences and correlations remained uncertain.

These model parameters characterize the joint behavioral distribution, not isolated neural processes. Unequal shared inputs, correlated effector fluctuations, altered cue detection or decision thresholds, biomechanical delays, and intermittent strategies can generate similar observations. The limited recovery of moderate correlation differences in simulations underscores the uncertainty. The models also do not account for the mechanics of supported versus unsupported reaching, the temporal availability of foveal target information, or the spatial consequences of different timing strategies.

An additional computational hypothesis concerns anticipatory interference in Cohort A. Relative to isolated saccades, the median paired initiation cost was 33 ms during concurrent preparation and execution, but 350 ms when a future reach was to be withheld until a separate cue. Both coordinated tasks require a planned reach; the disproportionately large cost with separate cues is consistent with interference from preparing and withholding a forthcoming manual response during gaze initiation. Stochastic accumulator accounts of saccade initiation relate latency to preparatory state, accumulation rate, and threshold (Carpenter & Williams, 1995). A later release of a gating process, slower accumulation, altered threshold, or uncertainty about temporal expectations could generate this pattern. The shift in early as well as late quantiles argues against an explanation based solely on rare very late events, but cannot distinguish these alternatives. A multiplicative rescaling of latency can also produce correlated increases in median and MAD without a distinct variability mechanism. Formal comparisons of additive delay, time scaling, and response-state mixtures may constrain statistical explanations. Because anticipation, withholding, target preview, and cue timing are not independently manipulated in this design, the behavioral finding does not isolate inhibitory gating.

## Implications for rehabilitation and future analysis

Our earlier work linked ocular and manual control deficits after stroke (Rizzo et al., 2017) and examined feedback about both gaze and reach endpoints (Rizzo et al., 2019). The present findings motivate prospective tests of cue timing as a rehabilitation variable. The waiting interval must be included in measures of overall efficiency; prompt gaze initiation and short cue-relative reach times do not necessarily translate into shorter or more accurate task completion.

A first experiment should distinguish the benefit of foveating the target from the benefit of extra preparation time. At matched preview durations, participants could reach toward targets at several eccentricities while maintaining central fixation or after looking directly at the target. Eye tracking should verify fixation and quantify retinal eccentricity at reach onset. This distinction matters because large gaze shifts occurred on a median of 35% of checked reach-only trials in Cohort B. Instructed fixation alone cannot establish that participants relied on eccentric viewing.

A second experiment could vary temporal scaffolding within participants by interleaving simultaneous cues, short and long gaze leads, and self-paced sequencing. Independently varying target preview and the interval between go cues would help separate visual acquisition from motor preparation. Measuring the actual interval from gaze arrival to hand onset alongside endpoint error, movement duration and total completion time would reveal whether any gain in accuracy carries a time cost. Retention without cues and transfer to everyday object-directed reaches would provide stronger tests of rehabilitation potential. A complementary design could cross the anticipation of a future hand response with whether it must be actively withheld, independently varying the inter-cue interval and whether the future reach target is known during saccadic preparation. This would distinguish preparatory competition from selective inhibitory gating and altered temporal expectation.

Eye–hand assessments after stroke may benefit from measuring not only whether individuals can reach accurately or initiate saccades promptly, but also how performance changes when a second effector is introduced or when action components are temporally separated. An individualized pattern of benefit or cost could ultimately inform hypotheses about when to practice integrated movements and when advance gaze acquisition and preparation might be useful. The current results do not support a clinical recommendation for supported versus unsupported reaching or concurrent versus sequential training; they identify questions for validation in controlled, adequately powered studies.

The present participant-level findings can be evaluated from available exports, but a mechanistic account requires more precise and independently validated measures. Priorities are to verify fixation and target acquisition, absolute starting and endpoint coordinates, velocity and movement trajectories, submovement/correction measures, matching denominators, and uncertainty in latency marks. A joint hierarchical trial model could estimate participant-specific task effects and their covariance while propagating reference uncertainty, rather than defining responder categories or treating individual estimates as fixed. Generative comparisons of additive delay, temporal scaling and mixtures of preparatory states could distinguish statistical accounts of sequential latency. Model validation should include predictive checks of marginal latency quantiles, covariance and interval distributions, prior sensitivity, convergence diagnostics and parameter recovery. These are proposed extensions, not completed findings.

## Limitations

The sample was small (eight controls and five participants per stroke cohort). Multiple comparisons and correlations were exploratory, with wide intervals and no prospectively registered hierarchy. The absence of corrected significance in the focal contrast family restricts inferential claims. Cohort B lacked configuration-matched controls; support, target geometry, acquisition timing, participant characteristics and acquisition period are confounded. No causal inference about mechanical assistance, impairment severity or a support-by-task interaction is possible. Paired participant contrasts establish individual change rather than group-median differences, but are sensitive to outliers and the outcome metric. Trial-level correlations require adequate observations per target and verification of the new analysis implementation; associations do not establish a direction of causality. Individual bootstrap intervals are conditional on reviewed trials and do not measure repeatability across sessions; target composition and within-block dependence may affect uncertainty. Comparing contrasts sharing a baseline may introduce statistical coupling, as illustrated by the split-reference analysis. There is no validated threshold for a clinically meaningful response or adequate sample for subgroup classification.

Manual annotation, multistep saccades and coarse hand sampling can influence timing estimates. Trial retention was unequal and rejected stroke trials were often poorer, which may bias results. Target onset occurred earlier in LtR than in other conditions and cue times were programmed rather than recorded. Fixed task order and differences in temporal expectation, learning, and fatigue may contribute to the observed contrasts. The reach-only condition relied on instructed fixation with incomplete verification. Target amplitude/direction and clinical covariates were not included in the paired-latency Bayesian models. The available FMS referred to the affected UE, which was not confirmed to be the tested arm in every case. Finally, the Bayesian models describe behavioral distributions under simplifying assumptions and cannot identify a causal neural mechanism. The findings require prospective replication with controlled task cueing and apparatus comparisons.

# Conclusions

Stroke was associated with greater variability in concurrent eye–hand timing, with Bayesian models favoring increased hand timing variability and leaving shared timing differences unresolved. Separate eye and hand cues imposed substantial saccadic initiation costs in the supported stroke cohort and were accompanied by greater reaching error in all five participants. Unsupported participants showed heterogeneous spatial response profiles rather than a systematic sequencing benefit. Individual improvements in alternative tasks sometimes accompanied reduced cue-relative initiation costs, but neither a longer gaze lead nor reduced temporal variability consistently explained improvement. These exploratory results motivate a focus on the efficient organization of coordinated action and its spatial consequences, with prospective within-participant manipulations of preparation, cue timing, visual preview, and arm support needed to establish mechanisms.

# Declarations

Ethics approval: The study was approved by the NYU Langone Health Institutional Review Board (IRB protocol s23-00014).

Funding: This work was supported by the Eunice Kennedy Shriver National Institute of Child Health and Human Development of the National Institutes of Health (NIH) under award number R21HD107353. The content is solely the responsibility of the authors and does not necessarily represent the official views of the National Institutes of Health.

Competing interests: The authors declare no competing interests.

# Figures

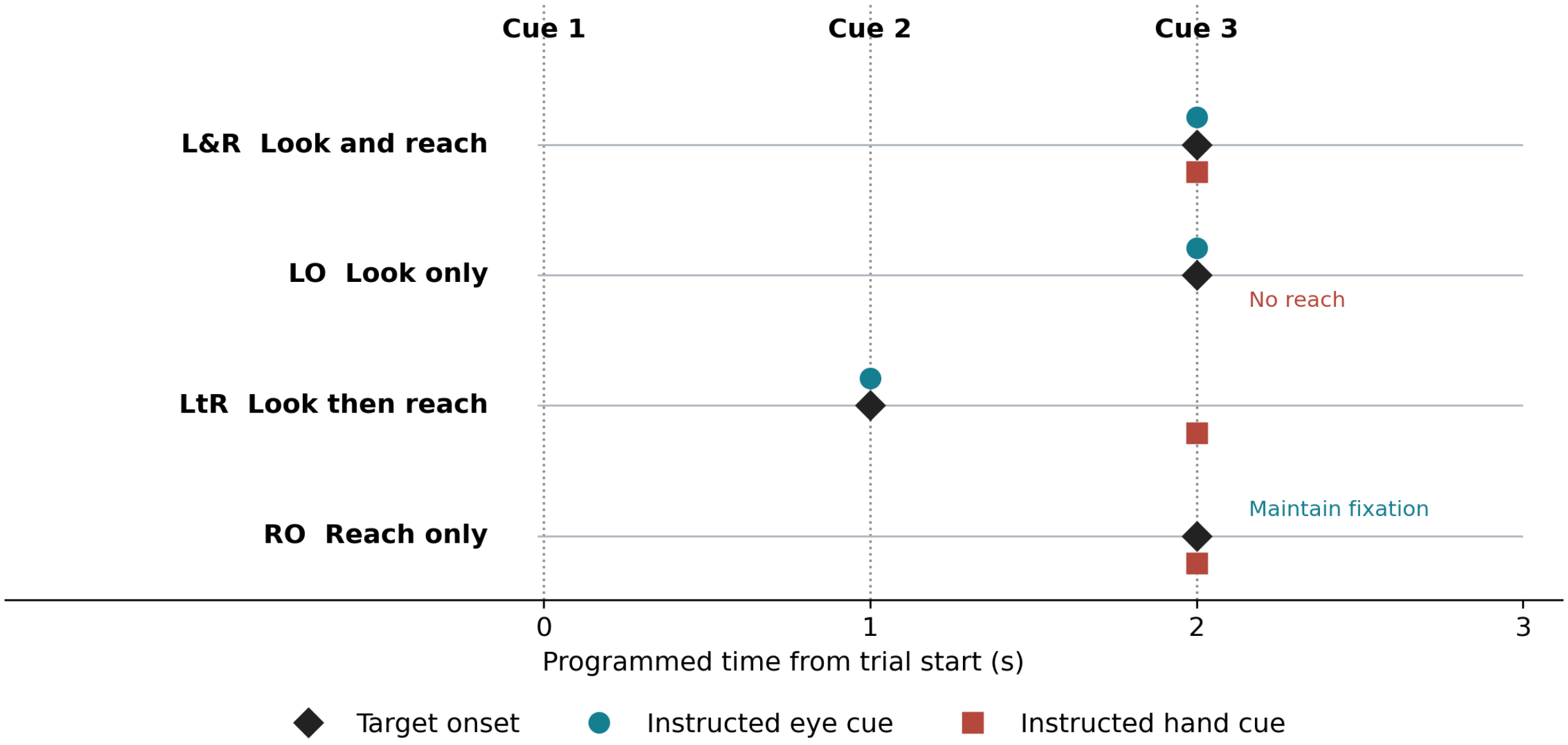

Figure 1. Four-condition eye–hand coordination paradigm. Programmed auditory cues occurred at 0, 1, and 2 s. The target appeared at the second cue for LtR and at the third cue in the other tasks. The eye and hand cues indicate instructed response times, not recorded movements. L&R, look and reach; LO, look only; LtR, look then reach; RO, reach only.

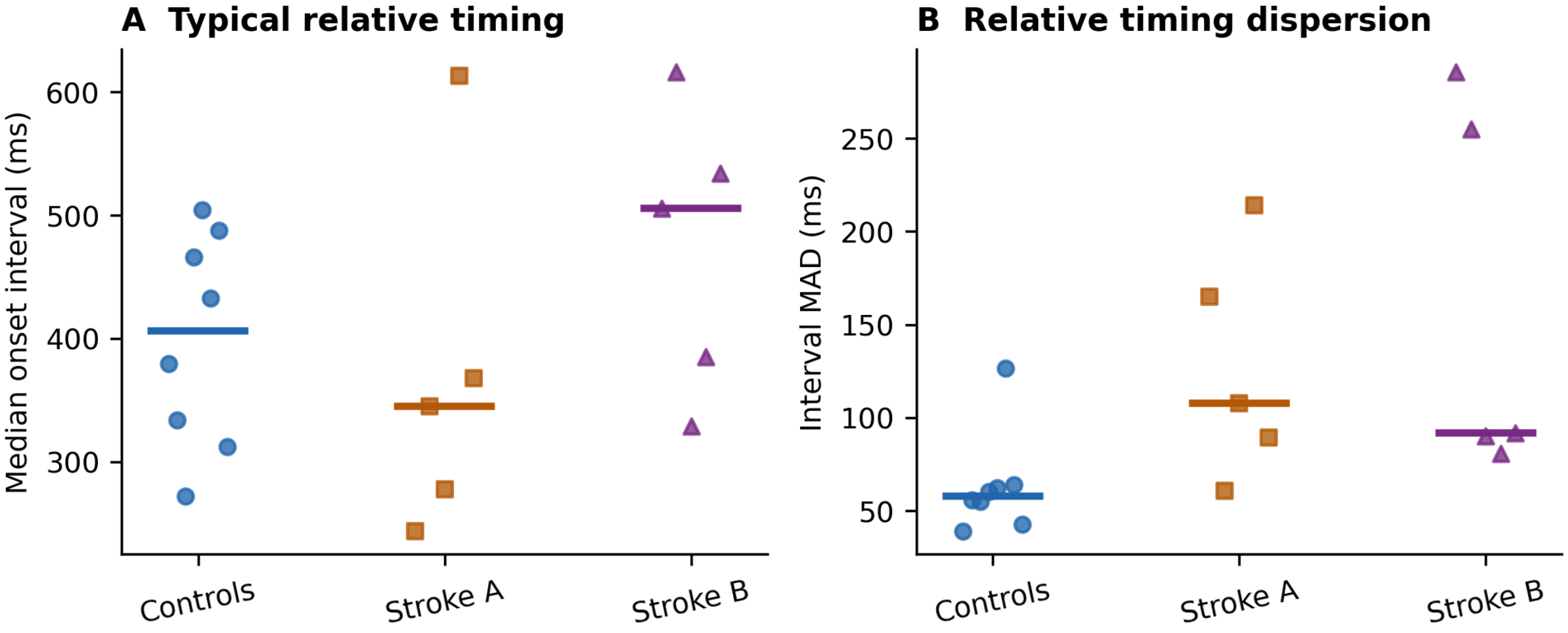

Figure 2. Relative timing during concurrent eye–hand coordination. (A) Participant median reach-minus-saccade onset interval. (B) Participant-level interval MAD. Each symbol is one participant; horizontal marks are cohort medians. Only controls and Cohort A share the acquisition configuration.

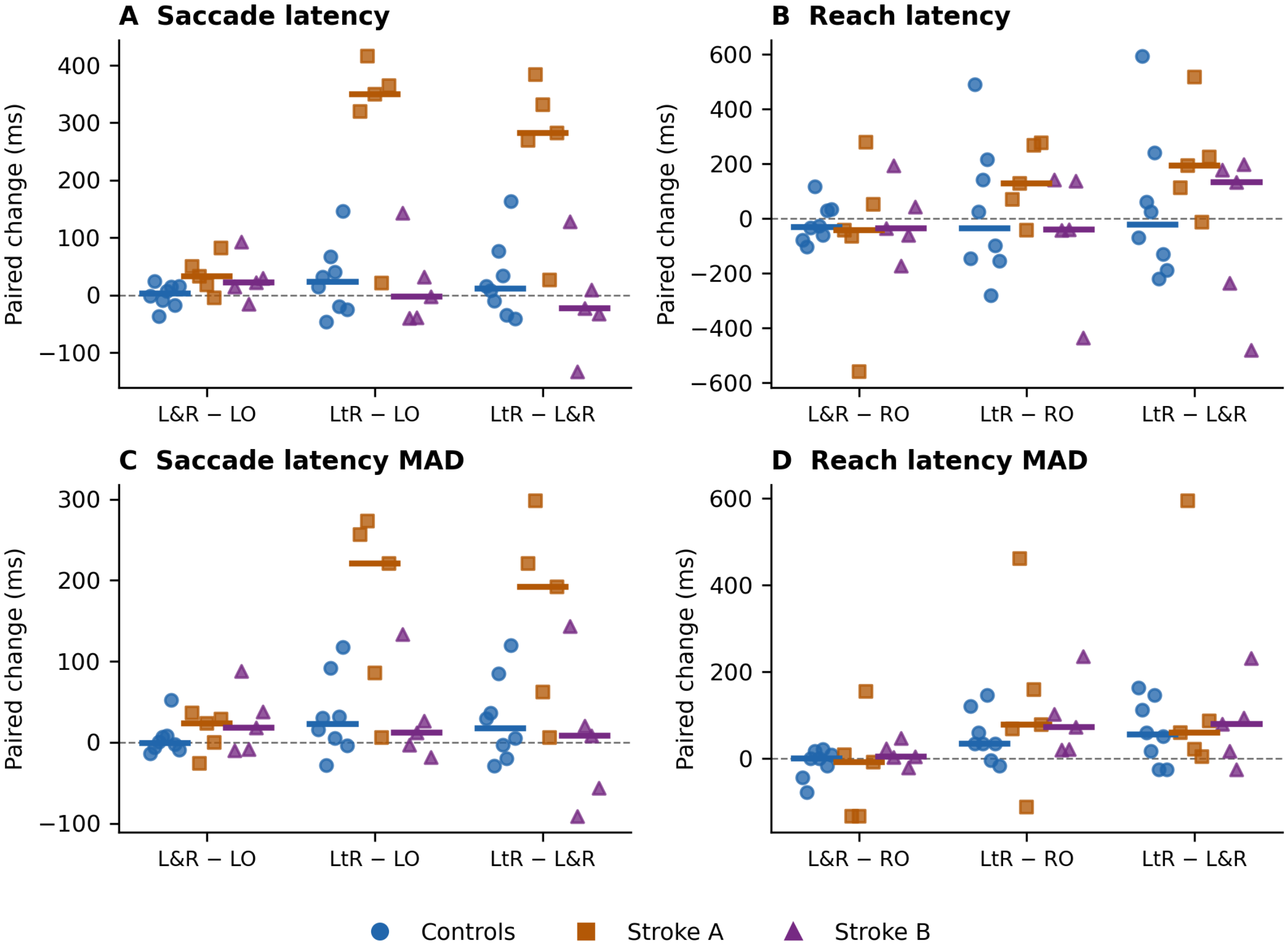

Figure 3. Paired timing costs of coordinating effectors. Participant median latency differences (A, B) and latency MAD differences (C, D), referenced to the indicated single-effector or concurrent condition. Each symbol is an individual paired contrast; bars are cohort medians. Positive changes indicate longer or more variable latency.

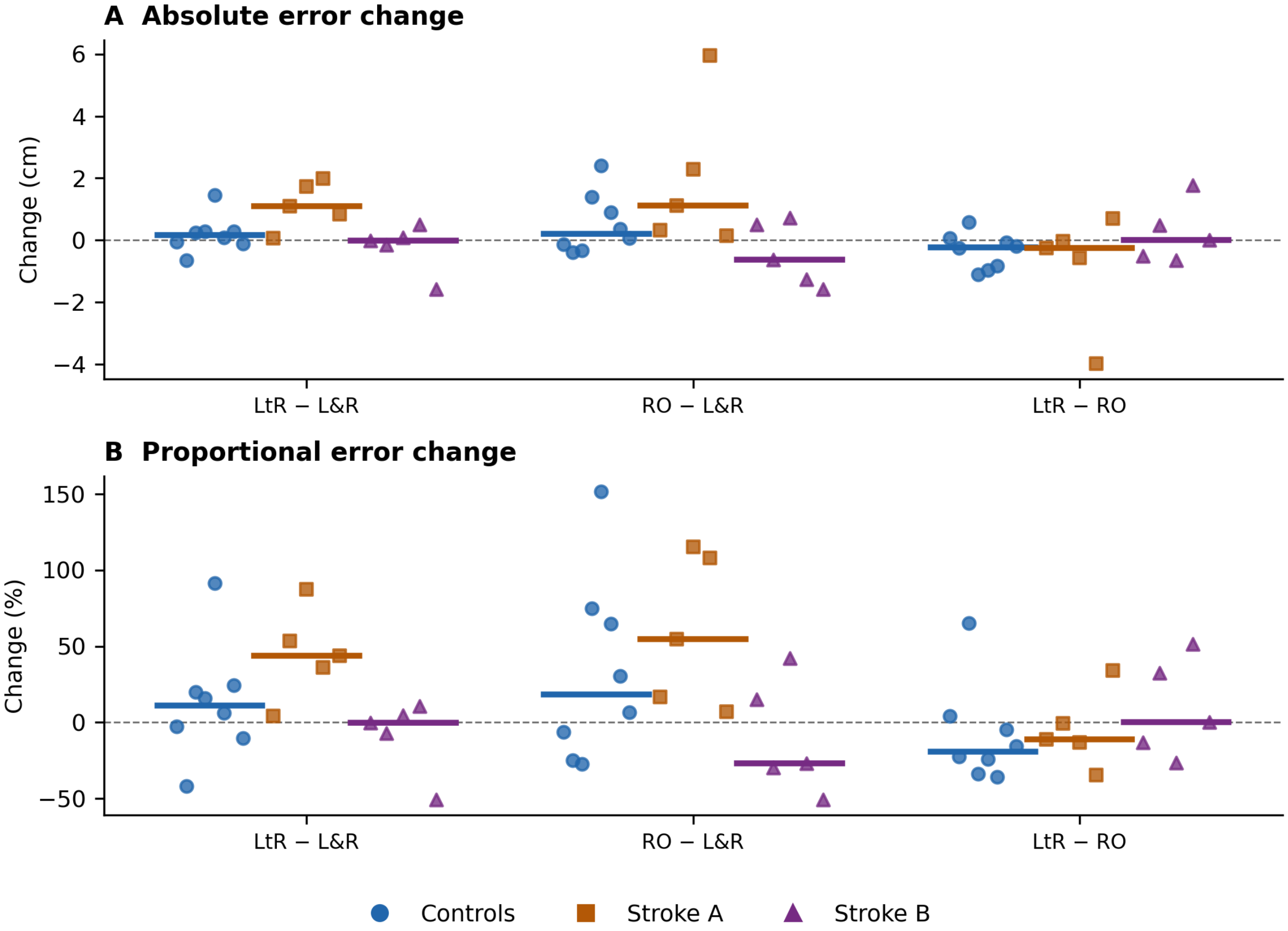

Figure 4. Paired spatial consequences of coordination. (A) Difference in participant median 2D reach displacement error (cm). (B) Proportional change for each participant relative to the indicated reference condition. Each symbol is one participant; bars are cohort medians. Positive values indicate greater error. Cohort B comparisons with controls are unmatched.

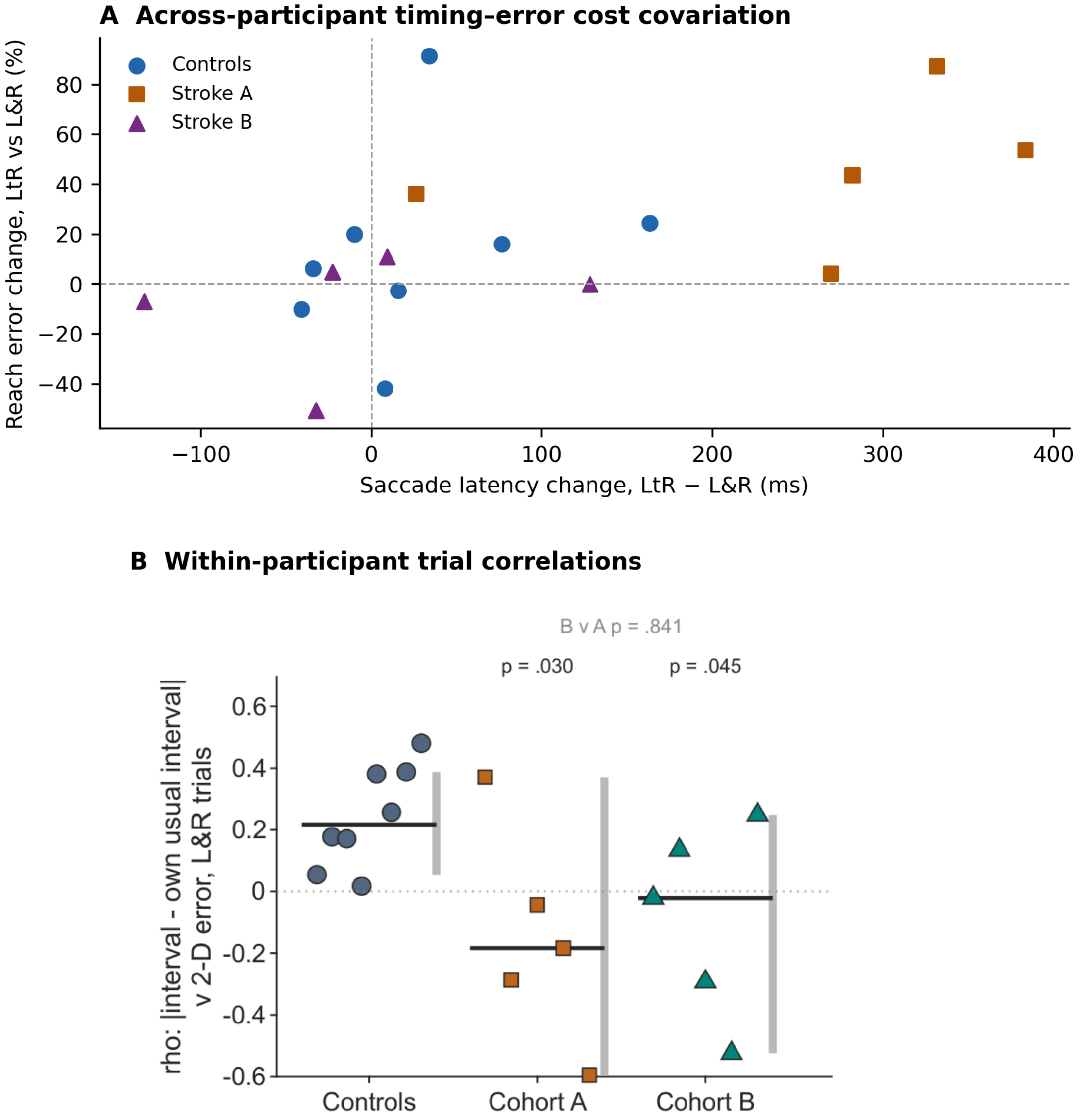

Figure 5. Timing–accuracy relationships. (A) Participant-level change in median saccade latency versus proportional change in median 2D reach displacement error (LtR relative to L&R; exact participant summaries). (B) Participant-specific correlations between trial-level absolute deviations from typical eye–hand intervals and same-trial 2D error during L&R, centered within target. Panel B retains the source colors and shows participant points, group medians and observed ranges; tests are nominal, exploratory rank-sum comparisons. Both panels are associative, not causal.

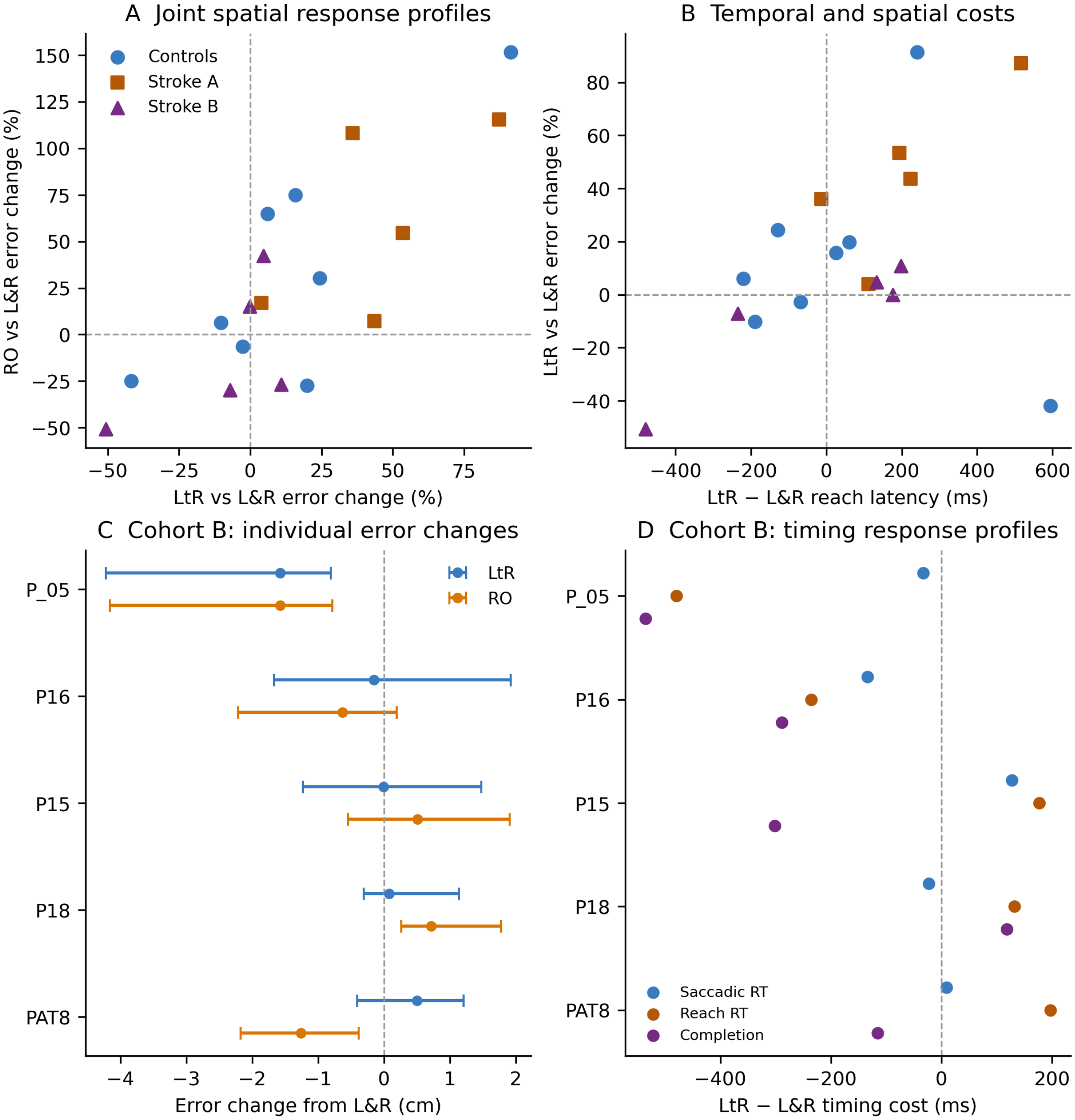

Figure 6. Individual response profiles and coordination demands. (A) Percentage changes in median spatial displacement error in LtR and RO relative to L&R; each point is one participant. (B) Paired reach initiation latency change and proportional error change, LtR relative to L&R. (C) Absolute error changes for unsupported participants; intervals are percentile 95% intervals from 20,000 target-stratified trial resamples, conditional on accepted trials. (D) Within-participant saccadic and manual latency changes and completion time from the hand cue, excluding the programmed waiting interval. Negative changes indicate lower error or shorter time. Profiles are exploratory, not clinical responder classifications. Only Cohort A has matched controls.

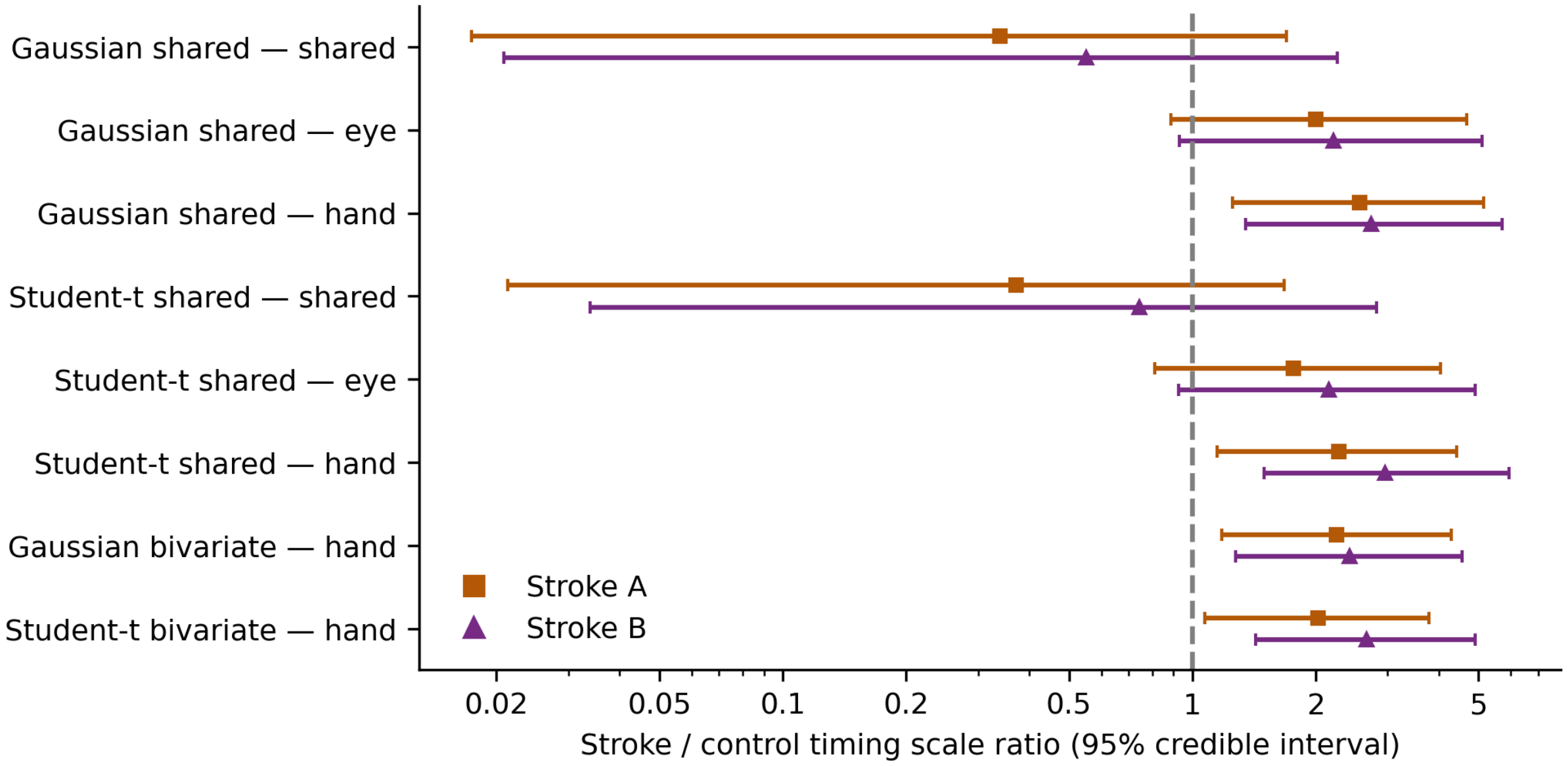

Figure 7. Bayesian scale ratios. Posterior stroke-to-control ratios and central 95% credible intervals for shared, eye-specific and hand-specific timing scales from the equal-loading model, and marginal hand scales from the unconstrained bivariate model. The dashed line is unity. Student-t and Gaussian likelihoods distinguish robustness to tail behavior. Only Cohort A shares the control configuration.